\documentclass[aps,twocolumn,reprint]{revtex4-2}
\usepackage[dvipsnames]{xcolor}
\usepackage{soul}
\usepackage[T1,T2A]{fontenc}
\usepackage[utf8]{inputenc}
\usepackage[russian,english]{babel}
\usepackage[version=3]{mhchem}
\usepackage{graphicx}
\usepackage{ulem}
\begin{document}

\title{THz waveform manipulation through adjustable Fano-like interference \\ in photo-excited gallium arsenide}


\author{I.A.~Novikov}
\author{M.A.~Kiryanov}
\author{V.I.~Stadnichuk}
\author{T.V.~Dolgova}
\author{A.A.~Fedyanin}
\email{fedyanin@nanolab.phys.msu.ru}

\affiliation{Faculty of Physics, Lomonosov Moscow State University, 119991 Moscow, Russia}
\begin{abstract}
   Pronounced reshaping of the satellite terahertz pulse formed by internal reflections is observed upon transmission through an optically excited GaAs wafer. The changes include pump-dependent modifications of the temporal profile, in addition to attenuation caused by absorption in the photo-generated electron-hole plasma. The observed behavior is explained by a phenomenological model based on a temporal analogue of Fano-type interference, arising from the superposition of a wave reflected at the semiconductor-air interface and a delayed wave re-emitted by photoexcited charge carriers. The results show that temporal-domain Fano-like interference can provide a mechanism for optical control of terahertz waveforms.
\end{abstract}
\maketitle
\section{Introduction}

Controlling terahertz (THz) radiation is an important challenge in modern photonics because THz waves bridge the gap between optics and electronics and enable applications in spectroscopy~\cite{THz_spectroscopy_rev, Rej_Rad_THz_spectroscopy}, imaging~\cite{THz_imaging_rev,DeepLearn_THz_SP_Imaging_2025}, sensorics~\cite{Zhang_THz_metamaterial_sensor_2025,Terahertz_metamaterial_sensor_2026} and ultrafast communications~\cite{THz_6G_communications,Nkeck_THz_encoding_2022,Blanchard_THz_memory_2022,THz_holographic_encryption_2025}. The development of approaches for active manipulation of THz fields is  essential for implementing functional components such as temporal and spatial modulators and shutters \cite{guan_recent_2022,Active_THz_EO_modulator,rasilainen_hardware_2023,Jin_Photo_generation_heterostruct_2025}.
Among various control strategies, ranging from metamaterials~\cite{Ahmad_reconf_thz_metasurf,Jung_Reconf_THz_metamaterial_2022} and microelectromechanical systems~\cite{THz_modulation_with_DMD_2019} to materials with tunable carrier concentration, photo-excitation by femtosecond optical pulses stands out as a simple, contactless, and ultrafast approach \cite{beard_transient_2000,jepsen_terahertz_2011,he_alloptical_2021,jin_photoinduced_2022,chen2023plasma,Pan2025regulation}.
Optical excitation of semiconductors above the bandgap produces a dense electron-hole plasma that strongly modifies the dielectric function in the THz range. Gallium arsenide is one of the most efficient materials for this purpose because of its high electron mobility, small effective mass, and strong absorption near the band edge \cite{krotkus_semiconductors_2010,ulbricht_carrier_2011}. When an ultrashort laser pulse generates free carriers, the semiconductor conductivity changes on the picosecond time scale, leading to a strong modulation of the transmitted or reflected THz field. The basic mechanisms behind this process are well described by the Drude model and can be probed directly using optical-pump/THz-probe spectroscopy \cite{hebling_observation_2010,ulbricht_carrier_2011}. 

By tuning the optical fluence, pump-probe delay, and excitation geometry, one can control THz transmission, reflection, and diffraction, as well as all-optical temporal and spectral shaping of THz pulses \cite{Gingras_pulse_shaping2017,Photo_excited_plasmonic_metasurf_2017,sorgard_alloptical_2021,gorelov_unipolar_2025}. Such photoinduced modulation enables the realization of reconfigurable THz elements without lithographic patterning or electrical contacts, offering flexibility for high-speed operation in terahertz imaging, beamforming applications and metadevices such as polarization controllers or free-space guided-mode converters~\cite{georgiou_photogenerated_2014,al-naib_recent_2017,ReconfigurableTHzMetasurf2019,jana_reconfigurable_2022}.


Fano-type interference effects play an important role in many spectroscopic problems \cite{fano_effects_1961,Lukyanchuk_Fano2010,Limonov_Fano_res_photonics_2017,Frolov_Nanophotonics2022,Liu_Fano_control_in_GST_2022,Fu_Tale_of_two_res_2023,Li_phase_controlled_Fano_metasurf_2026}. In their general form, Fano resonances arise when a resonant contribution interferes with a smooth, non-resonant background, producing characteristic asymmetric amplitude and phase features.
The resonance shape is highly sensitive to small variations of the relative amplitudes and phases of the interfering contributions.
Such interference-based sensitivity makes Fano-type systems attractive for low-fluence optical control of terahertz metasurfaces \cite{manjappa_active_2017,Photo-excited_controllable_Fano_2017,Novikov_THz_JETP}.

Similar effects can occur in time-domain THz spectroscopy of photo-excited semiconductors. The pump-induced carrier response acts as a pathway with a controllable amplitude and phase, while the unexcited material provides a background. The superposition of these contributions produces temporal and spectral signatures analogous to Fano-type interference. 

Related concepts of temporal waveform control were demonstrated in the optical domain. Excitation of surface plasmons with lifetimes comparable to the pulse duration was shown to enable flexible reshaping of femtosecond optical pulses, including delays, splitting, and compression \cite{vabishchevich_femtosecond_2015}. Resonant sensitivity of the optical response to laser-induced permittivity changes led to pronounced, wavelength-dependent modifications of the relaxation dynamics on the picosecond timescale in optical pump–probe studies of plasmonic nanostructures~\cite{kiryanov_surfaceplasmonassisted_2025}. 

In this paper, the manipulation of the terahertz
waveform  is demonstrated by an optical excitation of GaAs
wafer. The temporal profile of the transmitted field is shown to arise from a temporal analogue of Fano-type interference, where the pump-induced carrier response and the unexcited semiconductor serve as interfering contributions.The superposition of these pathways leads to characteristic asymmetry in the profile of secondary internally reflected  pulse. As a result, the latter
exhibits not only the expected attenuation due to absorption in the photo-generated electron-hole plasma but also pronounced, pump-dependent changes in its shape. 

\section{Experimental}
The measurements were carried out using time-resolved optical pump-THz probe technique. An initial 100-fs pulse from regeneratively amplified Ti:sapphire laser (800 nm central wavelength, 1 kHz repetition rate) was split into optical pump, THz generation, and THz detection beams. The generation of THz radiation with central frequency of 0.5~THz (600 $\mu$m) and its subsequent detection were performed using optical rectification and electro-optical sampling in 0.5-mm-thick and 1-mm-thick ZnTe crystals, respectively. The optical pump pulse was used to create a homogeneous photo-excited layer on the surface of a 400-$\mu$m-thick semi-insulating gallium arsenide (GaAs) wafer. The thickness of the photo-excited layer was determined by a skin depth at 800 nm, $\sim 1 \mu$m, which was significantly smaller than the wavelength of THz pulse in GaAs.
THz radiation incident at an angle of 30$^\circ$ on the wafer surface formed a cylindrical $5 \times 3$~mm$^2$ spot. The optical pump beam was normally incident on the GaAs wafer. The optical spot diameter on the wafer surface was approximately 7 mm. The power of the pump beam was regulated by a half-wave plate and Glan-Taylor polarizer and ranged from 1 to 10 mW which  corresponded to the fluence ranging from 1.25 to 30~mJ/cm$^2$.

\begin{figure}[ht!]
\center{\includegraphics[width=\linewidth]{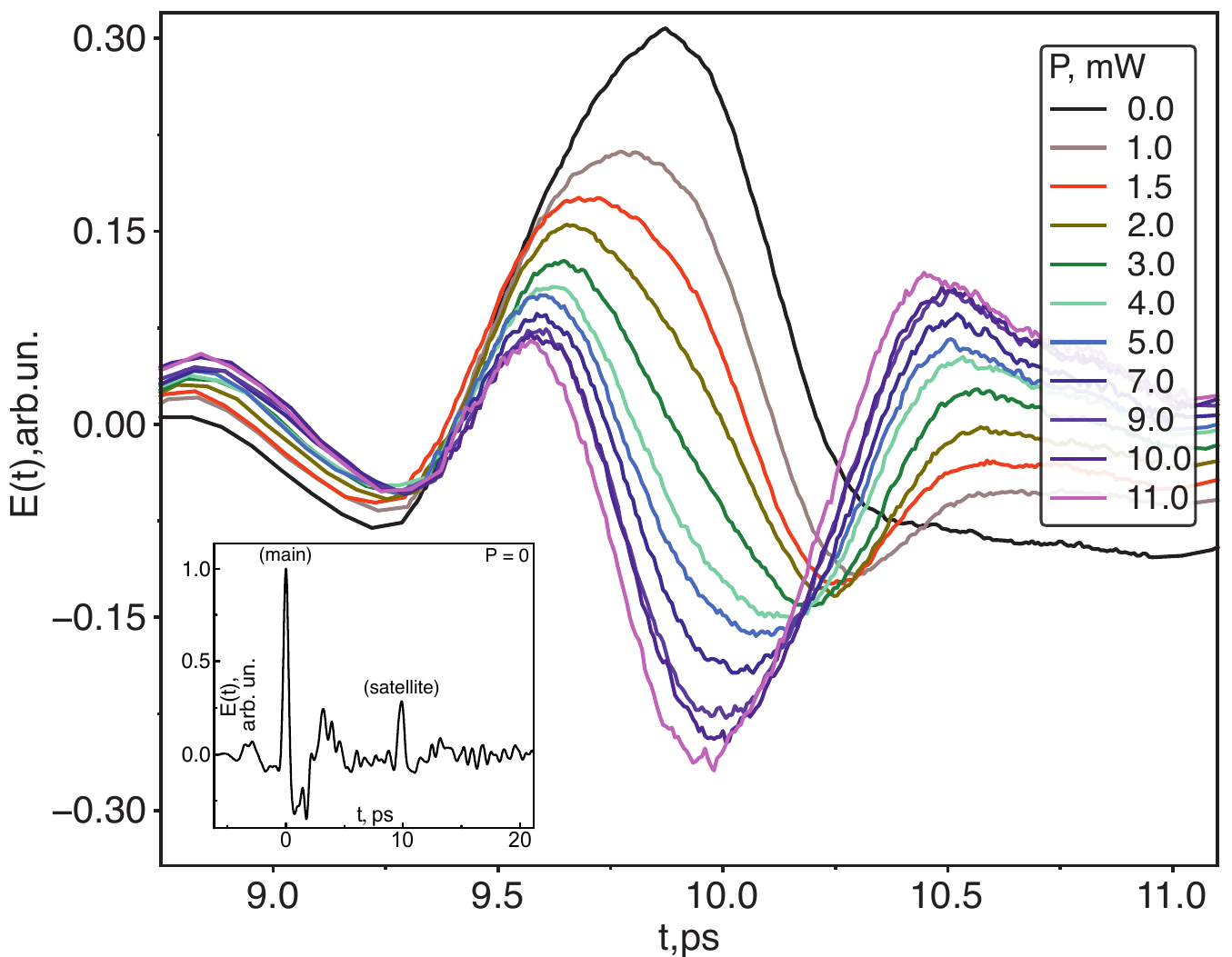}}
\caption{Temporal waveform of satellite pulse passing through homogeneously illuminated GaAs wafer. Power of optical pump pulse is varied from 1 mW to 10 mW. All curves are normalized to the maximum of the main pulse in each particular case. Inset: Temporal waveform E(t) of the THz pulse after transmission through unpumped GaAs wafer.}
\label{Fig:Satellite_field}
\end{figure}

The temporal dependence of the THz electric field $E(t)$ transmitted through optically excited GaAs wafer was measured as a function of optical pump power.
THz pulse $E(t)$ transmitted through the unpumped GaAs wafer is shown in the inset of Fig.~\ref{Fig:Satellite_field}. The electric field dependence $E(t)$ is a sequence of pulses with the same shape but different amplitudes, shifted one from another. The incident THz wave directly transmitted through the wafer forms the first pulse, $E_0$.
The THz wave reflected from the rear facet of the GaAs wafer, $E_{back}$, and its consequent reflection from the front facet forms the second pulse, $E_{sat}$. Hereinafter, the first, $E_0$, and the second, $E_{sat}$, pulses are referred to as the ``main'' and ``satellite'' pulses, respectively. Satellite pulse amplitude is three times as low as that of the main pulse. The delay between two pulses is 9.9~ps. Since main pulse experiences not only two but multiple reflections from the facets of the wafer, several pulses are expected to appear at longer delays. They do appear but are barely distinguishable from the background level.

When the optical pump is turned on, the temporal waveform of the THz pulse transmitted through the wafer starts to change. The amplitude of the main THz pulse decreases but its shape remains unchanged. The decrease of the pulse amplitude is associated with the optically-induced free carriers generation in gallium arsenide. It is well known that THz radiation is highly absorbed by photo-induced electron-hole plasma~\cite{greene_picosecond_1991,ulbricht_carrier_2011,xie_spatial_2013}. An increase in optical power leads to a creation of denser electron-hole plasma and higher THz absorption. Still even at high optical power there is no significant difference in the shape of the main pulse compared to the case of an unpumped wafer. 

A remarkably different picture is observed for the satellite pulse. The temporal dependence of the satellite pulse electric field $E_{sat}(t)$ for various optical pump power values is shown in Fig.~\ref{Fig:Satellite_field}.
When the GaAs wafer is illuminated even with a low-power optical pulse, the satellite waveform changes significantly. Original peak shifts towards shorter delays and decreases in amplitude, and a new feature, dip, appears at longer delays. Specifically, at a power of 1 mW, the original peak is centered at approximately 9.8~ps with an amplitude twice as small as that of the same peak when the wafer is unilluminated. The dip is centered at approximately 10.25~ps. Upon further increase in optical power, both features shift towards shorter delays. The amplitude of the peak keeps decreasing whereas that of the dip increases. At 10~mW optical power, the amplitude of the dip (now centered at approximately 9.9~ps) becomes comparable to that of the original peak when the wafer is not pumped with optical pulse.

\section{Discussion}

The experimentally observed modification of the temporal terahertz waveform can be interpreted within a phenomenological model that is analogous to Fano-type interference, but formulated in the time domain. In this picture, back-reflected pulse, $E_{back}$, splits into two waves. One wave originates from the interaction of $E_{back}$ with the photo-excited electron plasma while the other arises from its reflection from the semiconductor-air interface. Both waves interfere in the far field and form the satellite pulse, $E_{sat}$, with pump-dependent asymmetric waveform.

When the optical pump is turned on, the temporal waveform of the satellite pulse starts to diverge from that of the main pulse. The satellite waveform $E_{sat}(t)$ can be described as a result of the destructive interference between the two waves, each having the same profile as the main pulse $E_{0}(t)$ but shifted relative to each other in time: 
\begin{equation}
    E_{sat}(t) = A_1 \cdot E_{0}(t-\tau_0) - A_2 \cdot E_{0}(t-\tau_0-\Delta \tau) + C,
\label{Model_equation}
\end{equation}
where $E_{0} (t)$ is a temporal waveform of the main pulse, $A_1$ and $A_2$ are the amplitudes of the waves, $\Delta \tau$ is delay between them, $\tau_0$ is a delay of the first wave relative to the main pulse peak, $C$ is a background level. Here, the temporal profile of the main pulse $E_{0} (t)$ is normalized to its maximum value. 
It is seen from Fig.~\ref{Fig:Satellite_field} that the amplitude of the second wave, $A_2$, increases with the optical power in contrast to the one of the first wave. The following condition on both amplitudes should be fulfilled:
\begin{equation}
    A_1^2 + A_2^2 <1.
    \label{condition}
\end{equation}
The equation~(\ref{Model_equation}) with the condition~(\ref{condition}) was used to fit satellite waveforms obtained in the experiment (Fig.~\ref{Fig:Satellite_field}) and to extract the values of parameters $A_1,A_2,\tau_0,\Delta \tau$ for each value of optical pump power. At first, the model was applied to the profile of THz pulse transmitted through the unpumped GaAs wafer. The temporal profile of the satellite pulse was modeled as a copy 
of the main pulse (Eq.~\ref{Model_equation} without the second summand). The best fit was achieved for the following set of parameters: $A_1 = 0.33$~arb.un., $\tau_0 = 9.85$~ps. The derived value of $\tau_0$, that was the total propagation time of back-reflected THz pulse inside the material, was then held fixed for the entire set of fits at non-zero optical power. The obtained $A_1$ value served as an upper bound for the amplitude of the first wave.

\begin{figure}[ht!]
\center{\includegraphics[width=\linewidth]{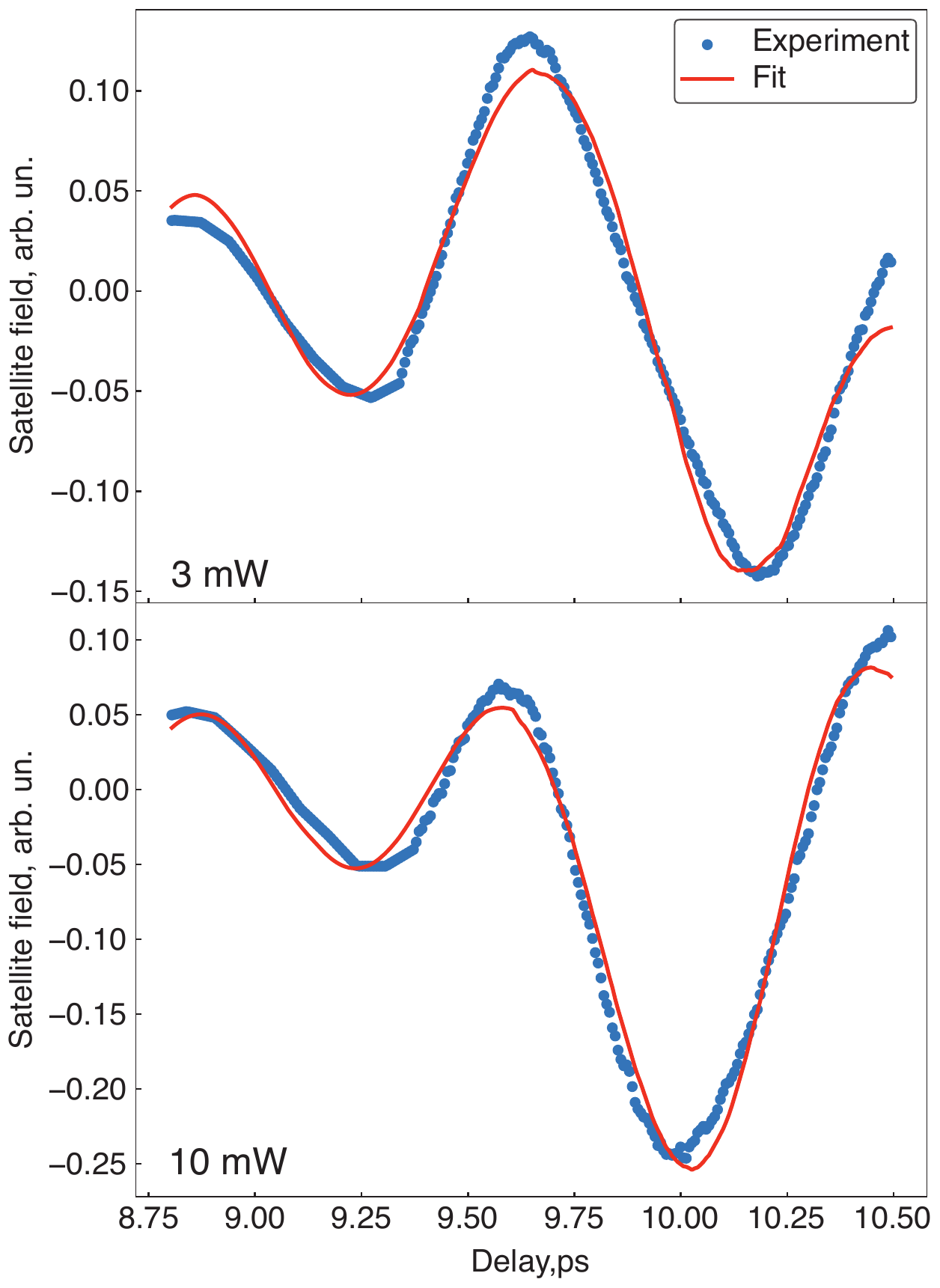}}
\caption{The fit of the Eq.~(\ref{Model_equation}) to the obtained satellite temporal waveforms for the two values of optical pump power: 3~mW (a) and 10~mW (b). The fitting curves are shown as red curves while the experimental data are blue circles.}
\label{Fig:Approximation}
\end{figure}

\begin{figure}[ht!]
\center{\includegraphics[width=\linewidth]{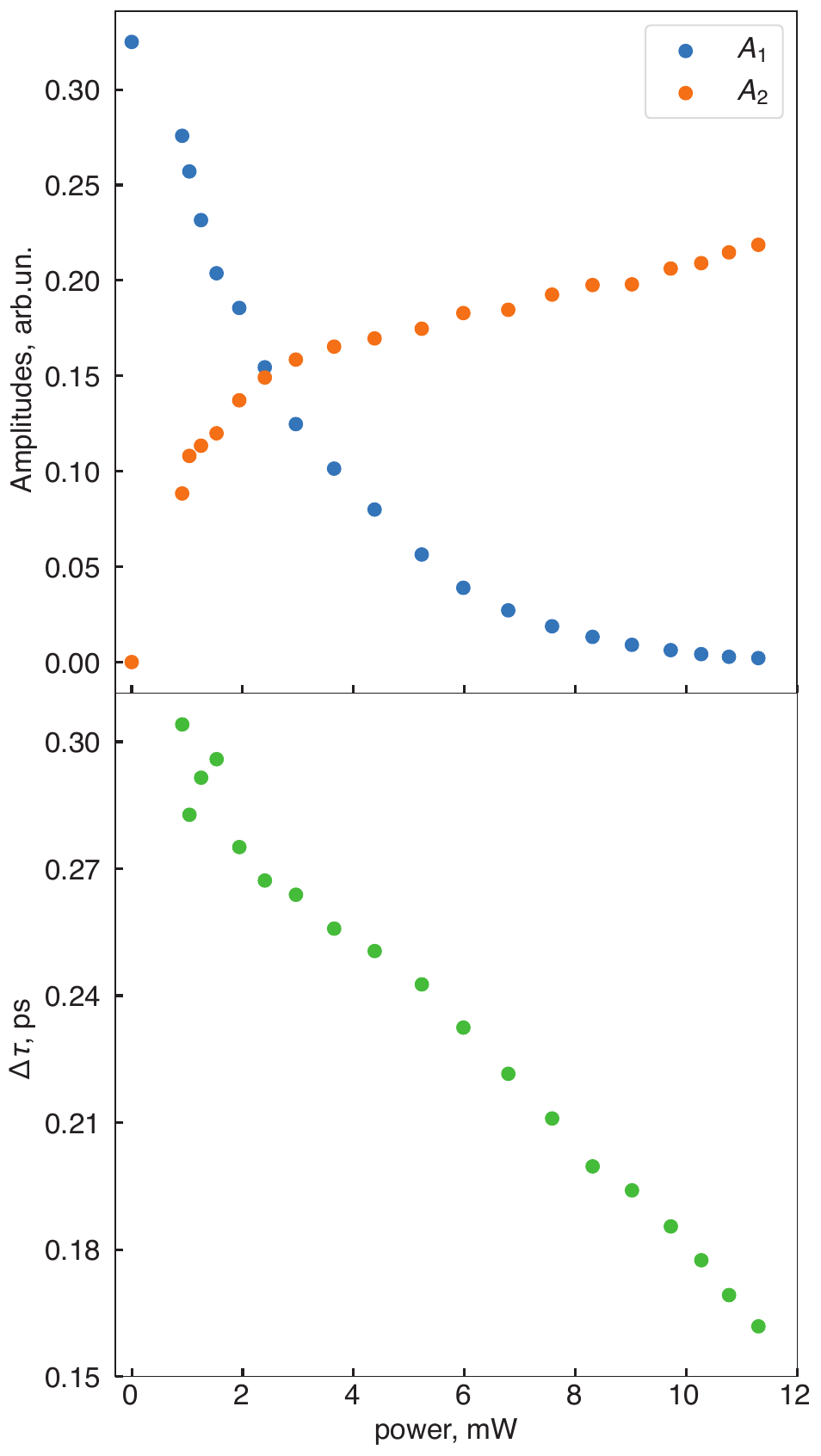}}
\caption{The dependence of adjustable parameters $A_1,A_2$ and $\Delta \tau$ on the power of optical pump pulse. $A_1$ and $A_2$ denote the amplitudes of two waves that form the satellite pulse, $\Delta \tau$ is a delay between the waves.}
\label{Fig:Fit_params}
\end{figure}

Fig.~\ref{Fig:Approximation} shows the result of fitting the satellite waveform with Eq.~(\ref{Model_equation}) for two different optical pump powers. A good agreement between the analytical and experimental curves is observed in both cases. The model can adequately reproduce the delays that correspond to the waveform extrema as well as the electric field values for the majority of delays. The dependences of all the fitting parameters on the optical pump power are shown in Fig.~\ref{Fig:Fit_params}. 
With increasing optical pump power, the amplitude of the first wave drops from 0.33 to the background level. In turn, the amplitude of the second wave grows from zero to about 0.22 at a pump power of 12~mW. The time delay $\Delta \tau$ between two waves decreases with optical power from about 300~fs to 160~fs within the range of optical pump powers used.

Thus, the second wave arrives several hundreds of femtoseconds later than the first one. The observed delay is on the same timescale as the characteristic thermalization times for free carriers in gallium arsenide~\cite{beard_transient_2000}. Therefore it can be assumed that the second wave is emitted during an intraband transition in GaAs. These processes results from charge-charge and charge-phonon interactions and require one of the interacting particles to have an excess energy. In the experiment the THz pulse is delayed by 10 ps relative to the optical pump pulse. By this time all the photo-generated electrons thermalize and occupy the lowest energy states in the conduction band~\cite{beard_transient_2000} where they will remain for a while since the recombination time ($\tau_R \sim 1$~ns in bulk GaAs~\cite{beard_transient_2000,georgiou_photogenerated_2014}) is significantly longer. 

A THz wave can transfer its energy to the free electrons of plasma and excite them to higher energy states within the conduction band. The excited electrons eventually emit a secondary THz wave. The emission is delayed with respect to the moment of absorption by an interval determined by intraband thermalization time. Still, a portion of the incident THz wave can propagate through the subwavelength layer of photo-generated electron plasma without distortion and delay.

In our model (See Eq.~\ref{Model_equation}) the adjustable parameter $\Delta \tau$ corresponds to the intraband thermalization time. The latter depends strongly on the concentration of free electrons $N_{c}$ in the photo-excited layer which can be controlled by the optical pump power $P$. An increase in electron density $N_{c}$ with $P$ leads to a higher collision rate, resulting in shorter intraband thermalization time~\cite{hendry_reduction_2007} and lower $\Delta \tau$. The photon-electron interaction cross-section also increases, leading to stronger absorption of the back-reflected THz wave, $E_{back}$. Consequently, the amplitude $A_1$ of the wave transmitted through the photo-excited layer is reduced, while the amplitude $A_2$ of the re-emitted wave grows. The trends are observed in the experiment (Fig.~\ref{Fig:Fit_params}).

The back-reflected THz wave, $E_{back}$, induces polarization both in unperturbed GaAs and photo-induced electron plasma radiating secondary waves with amplitudes $A_1$ and $A_2$, respectively. The response of the plasma is delayed, and the secondary field has the opposite sign due to the boundary conditions for the reflection from the plasma layer with negative susceptibility. The sign reversal causes the destructive interference in the far field. Comparability of the delay between the interfering pulses and their duration yields the significant asymmetry of resulting satellite waveform. The effect can be considered as time-domain analogue of Fano interference.





The main pulse is the result of interference between the similar waves. Thus, temporal profiles of both main and satellite pulses are expected to change similarly under the optical excitation. The experiment, however, reveals otherwise. Under photo-excitation with optical pulses of varying power the main pulse changes only in amplitude. The reason of the difference between the main and satellite waveform modification upon the photo-excitation lies in the boundary conditions. The sign of the transmitted field is conserved, but it is reversed in the reflection configuration. Therefore, the back-reflection geometry proves to be more advantageous than the transmission geometry. 

In summary, the Fano-like modification of the temporal waveform of a terahertz pulse transmitted through a bulk GaAs wafer under optical excitation has been studied experimentally. Along with the expected power-dependent attenuation the satellite pulse undergoes the gradual transformation of the waveform from peak to dip. At an intermediate stage, the signal shape turns into asymmetric. These observations are consistent with a phenomenological picture based on temporal analogue of Fano interference. In this model the resulting waveform is determined by the relative amplitudes and delay between the wave internally reflected from the GaAs-air interface and delayed wave re-emitted by optically excited electron plasma. The satellite waveform modification becomes pronounced because the carrier-related contribution undergoes a sign reversal upon reflection from a plasma layer. The observed effect expands the capabilities of terahertz pulse shaping and may find applications in temporal modulation and encoding of terahertz signals, reconfigurable terahertz components, time-resolved spectroscopy, and coherent control schemes.

Equipment provided by the MSU development programme (No.~0259-44-2022) was used in the experiment. The work was financially supported by grants of the Russian Science Foundation, No.~24-12-00210 (experiment) and No.~25-72-00069 (processing \& model-based data analysis).

\bibliography{zotero}


\end{document}